# How to Recall Using Stochastic Quantum Spiking Neural Networks

Dean Brand[1,2], Jiechen Chen[3*], Bipin Rajendran[4], Osvaldo Simeone[4], and Francesco Petruccione[1,2]

[1]*Department of Physics and School of Data Science and Computational Thinking, Stellenbosch University, Stellenbosch, South Africa*
[2]*National Institute for Theoretical and Computational Sciences (NITheCS), Stellenbosch, South Africa*
[3]*Department of Engineering, King’s College London, London, United Kingdom*
[4]*Institute for Intelligent Networked Systems, Northeastern University London, London, United Kingdom*
*jiechen.chen @kcl.ac.uk

**Abstract** – Quantum spiking neurons keep state information between time steps: QLIF [1] neurons store memory in the measured qubit, while SQS [2] neurons use dedicated unmeasured qubits. This note introduces an SQS ansatz that adds a read gate per memory qubit, demonstrating long-term recall.

## I. Introduction

Spiking neural networks (SNNs) process sparse binary events and carry state from one time step to the next, supporting low-power hardware implementations. Quantum neuromorphic computing investigates whether improved performance could be obtained by implementing spiking neurons via quantum circuits. Two recent designs are the quantum leaky integrate-and-fire (QLIF) neuron [1] and the stochastic quantum spiking (SQS) neuron [2] (Fig. 1(a)-(b)). The QLIF neuron uses a single qubit. Input spikes rotate the qubit, and the excited-state population of the qubit acts as the membrane potential. The same qubit is measured to determine the spiking output, so that the neuron fires when this population crosses a threshold. In contrast, the SQS neuron uses several qubits and operates in a single shot. Input-output (IO) qubits are measured at every step, while memory qubits are never measured, and the neuron propagates their state from step to step. SQS neural networks (SQSNNs) can learn with a local rule, which was demonstrated on IBM quantum hardware [2].

The two designs differ in how state information is maintained and in how this state controls the output spikes. In QLIF, the memory and the measured qubit are the same, and thus the stored state always determines the output spikes. In SQS, the stored state is in the memory qubits, and each spike is a random sample obtained by measuring the IO qubits. SQS can thus propagate quantum state over time, but its spikes depend on this state only through the gates that couple the memory qubits to the IO qubits.

## II. Methods and Results

*Delayed classification.* Prior work tested QLIF and SQS mainly on classification tasks in which the label is read while the input is presented [1], [2]. Such tasks do not test whether a neuron holds information after its input has ended. Hence, this short contribution addresses delayed classification, as illustrated by Fig. 1(d). The system observes a number of frames recorded from an event-driven camera [3]. An event-driven camera produces a log of events corresponding to changes in the luminance of its pixels. Events are also referred to as spikes, followed by a silent delay of $d$ frames without input events. Then, a “go” cue is inserted as a fixed spiking pattern. Using rate decoding, the predicted class is the output neuron with the most spikes in this window. Each training batch draws the delay $d$ from set $\{0, 10, 20, 40, 80, 160\}$, so that the neural network must hold the class until the go cue, whenever it arrives.

*Read-gate ansatz.* In the original ansatz [2], each two-qubit gate is a controlled X rotation with the IO qubit as control and a memory qubit as target. These gates write to the memory, but no gate reads from it. Therefore, as illustrated by Fig. 1(c), we propose an SQS ansatz that adds a read gate after the write gate of each memory qubit. The read gate is a controlled Z rotation with the roles swapped, with the memory qubit as control and the IO qubit as target. This way, the memory rotates the IO qubit before measurement.

*Results.* All neural networks have one hidden layer, with 252 SQS neurons in the SQSNN with $N = 5$ memory qubits per neuron (256 with one memory qubit), 128 QLIF neurons in the QLIF-SNN and 257 LIF neurons in the classical SNN (256 with trainable leak factors), so that all neural networks have between $1.84 \times 10^5$ and $1.85 \times 10^5$ trainable parameters. They are trained with surrogate gradients for 50 epochs. Each test accuracy is averaged over 5 runs, with error bars that show the standard deviation. As illustrated by Fig. 1(e), the SQSNN with the proposed ansatz reaches 67% for $N = 5$ and 48% for $N = 1$. Both accuracies are the same at every delay, including $d = 320$ and $d = 640$, which correspond to 8 s and 16 s and are not seen in training. The SQSNN with the original ansatz [2] stays at chance. Note that this holds even for $d = 0$, because the response window starts only after the event stream has ended, unlike in the classification tasks of prior work. During the window, the spikes of this SQSNN depend only on the go cue, which is the same for every class. The QLIF-SNN reaches 21% at $d = 0$ and at most 13% at longer delays. The classical SNN, whose LIF neurons have the leak factor $\beta = 0.95$ [2], is more accurate at short delays, with 82% at $d = 0$, but its accuracy drops to 28% at $d = 80$ and to chance at $d = 160$. With a trainable leak factor $\beta$ for each neuron, the classical SNN keeps 81% at $d = 80$, but its accuracy drops to 49% at $d = 160$ and to chance at $d = 640$. Hence, a leaky membrane loses the class within a few membrane time constants, whereas the memory state of the proposed SQS neuron changes between input events only by a fixed unitary transformation. The code is available at https://github.com/SpikingJ/sqsnn-recall.

*Related work.* The SQS memory follows quantum recurrent neural networks (QRNNs) in which a memory register is never measured, while an IO register is measured and reset at every step [4], [5]. In these QRNNs, the registers interact through symmetric couplings, namely a fixed Ising-type evolution [4] or trainable ZZ rotations [5], so a single coupling both writes to and reads from the memory, and reference [4] found accurate predictions only for intermediate coupling strengths. The QRNN cell of reference [6] instead separates the two directions. Its input stage writes into the hidden state without altering the IO register, and, after a reset, an output stage of neurons controlled by the hidden state writes onto this register before it is measured. The original SQS ansatz lacks such an output stage, and the read gate adds its simplest version, a single controlled rotation per neuron. Adaptive gating has also been added to QRNNs to decide at each step whether the memory is updated [7], whereas the read gate acts on the output path. The partial measurement of the memory by the read gate resembles the weak measurements used in quantum reservoir computing, whose strength trades information extraction against back-action on the reservoir [8].

*Significance.* Quantum memory can be potentially more effective than classical memories in recurrent systems with a given number of trainable parameters. This paper instantiates SQS neurons [2] with the event-gated reads that are shown to be useful in recall tasks.

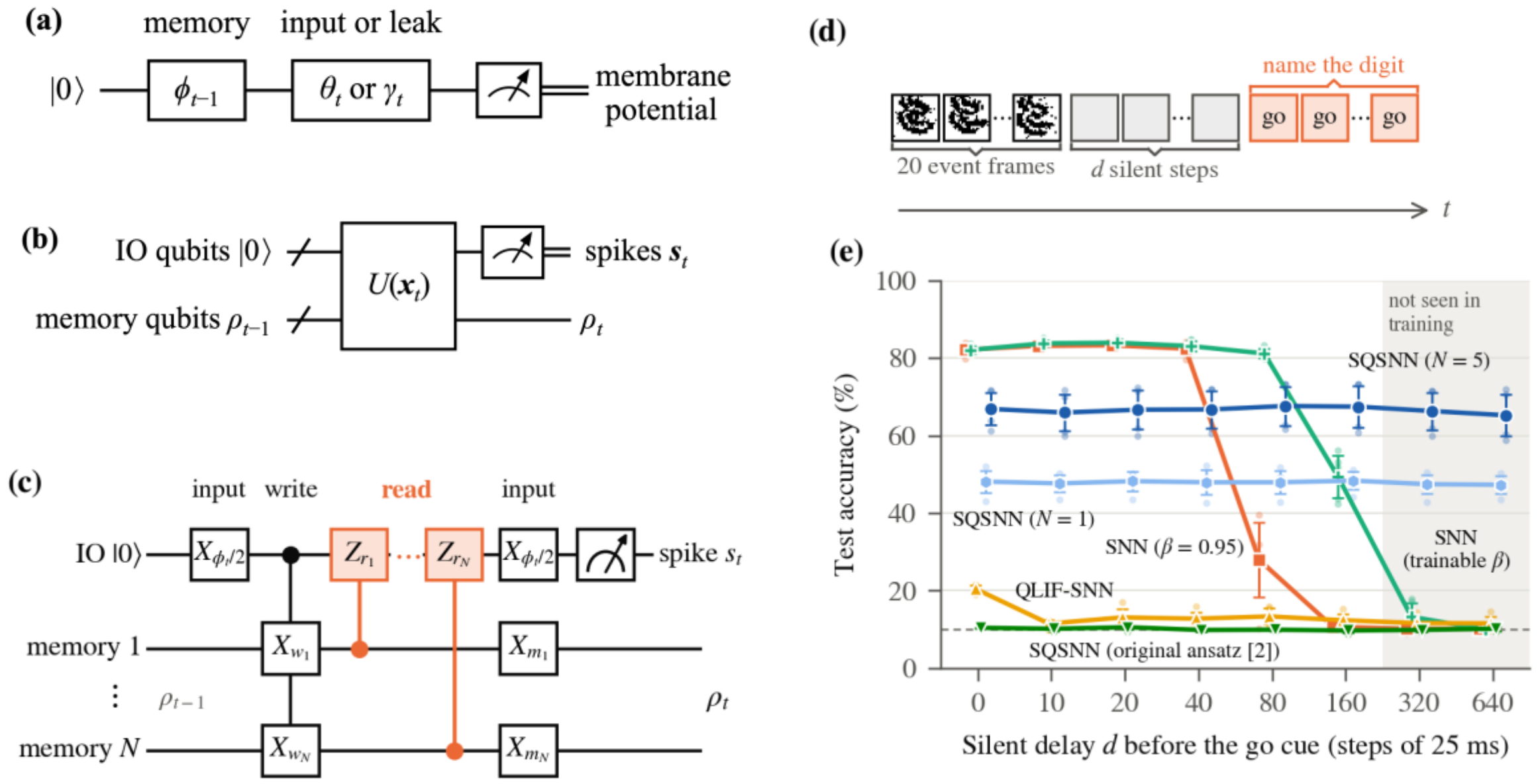

**Figure 1**. (a) QLIF neuron [1]. (b) SQS neuron [2]. (c) Proposed ansatz with $N$ memory qubits (orange: controlled Z rotations). (d) Delayed MNIST-DVS task. (e) Test accuracy against the delay $d$ at about $1.85 \times 10^5$ parameters, mean ± s.d. over 5 runs (dashed: chance; shaded: not seen in training).